\documentclass[fleqn,10pt]{JLA_article}

\usepackage[english]{babel}
\DefineBibliographyExtras{english}{}
\usepackage{hyperref}
\hypersetup{hidelinks,colorlinks,breaklinks=true,urlcolor=color2,citecolor=color1,linkcolor=color1,bookmarksopen=false,pdftitle={Family-Facing Learning Analytics in AI-Supported Math Homework: Between Visibility and Agency},pdfauthor={Conrad Borchers, Ziwen Yan, Cindy Peng, LuEttaMae Lawrence, Vincent Aleven}}

\PaperTitle{Family-Facing Learning Analytics in AI-Supported Math Homework: Between Visibility and Agency}
\Authors{Conrad Borchers\textsuperscript{1}, Ziwen Yan\textsuperscript{2}, Cindy Peng\textsuperscript{3}, LuEttaMae Lawrence\textsuperscript{4}, Vincent Aleven\textsuperscript{5}}
\affiliation{Corresponding author \textsuperscript{1}Email: \href{mailto:c.borchers@vanderbilt.edu}{c.borchers@vanderbilt.edu}. Address: Peabody College and College of Connected Computing, Vanderbilt University, 230 Appleton Place, Nashville, TN 37203, USA. ORCID iD: \url{https://orcid.org/0000-0003-3437-8979}}
\affiliation{\textsuperscript{2}Email: \href{mailto:zoeyyan@stanford.edu}{zoeyyan@stanford.edu}. Address: Graduate School of Education, Stanford University, 507 Lasuen Mall, Stanford, CA 94305, USA. ORCID iD: \url{https://orcid.org/0009-0009-4823-7174}}
\affiliation{\textsuperscript{3}Email: \href{mailto:cindypeng@u.northwestern.edu}{cindypeng@u.northwestern.edu}. Address: Northwestern University, 633 Clark Street, Evanston, IL 60208, USA. ORCID iD: \url{https://orcid.org/0009-0008-3599-2026}}
\affiliation{\textsuperscript{4}Email: \href{mailto:lu.lawrence@usu.edu}{lu.lawrence@usu.edu}. Address: Department of Instructional Technology and Learning Sciences, Utah State University, 2830 Old Main Hill, Logan, UT 84322, USA. ORCID iD: \url{https://orcid.org/0000-0001-6066-5096}}
\affiliation{\textsuperscript{5}Email: \href{mailto:aleven@cs.cmu.edu}{aleven@cs.cmu.edu}. Address: Human-Computer Interaction Institute, Carnegie Mellon University, 5000 Forbes Avenue, Pittsburgh, PA 15213, USA. ORCID iD: \url{https://orcid.org/0000-0002-1581-6657}}

\Abstract{Caregivers play an important role in middle school learning, yet learning analytics research has rarely examined how tutoring-system data should be represented when students and caregivers use the same information at home. We studied two AI-supported homework prototypes. Shared Goal-Setting presented students and caregivers with progress toward practice and mastery goals and configurable caregiver notifications. Instructional Conversation Support presented caregivers with current problem-solving traces and AI-generated suggestions for messages they could send to the student. We conducted two design workshops and six remote interviews with 16 middle school students and 10 caregivers. Caregivers favored interpretable progress information and content-specific guidance tied to students' current work. Students valued flexibility in goal setting and control over when caregiver involvement was activated. They also reacted negatively when system-generated motivational language was presented as wording for a caregiver to send. Our primary contribution is to identify family-facing learning analytics as a distinct design problem and to show how analytics-based homework support can balance caregiver actionability with student autonomy. The findings distinguish visibility from intervention and motivate role-specific designs for progress reporting, help activation, and generated communication.}

\Notesname{Notes for Practice}
\note{Caregiver involvement matters for middle school learning. We identify how students and caregivers want learning analytics to support shared goals and homework assistance while preserving student autonomy.}
\note{Caregiver-facing analytics should connect progress and difficulty information to a concrete support decision. Raw activity counts and mastery estimates gave caregivers limited guidance about what to do next.}
\note{Students valued control over goal changes and caregiver notifications. Systems that use learning traces to trigger family involvement should make this control visible and configurable.}
\note{Family-facing analytics should not assume that caregivers have sustained time or mathematics knowledge. Student access to tutoring support should remain available independent of caregiver participation.}

\Submitted{TBD}
\Accepted{TBD}
\Published{TBD}
\Volume{TBD}
\Number{TBD}
\Pages{TBD-TBD}
\Doi{TBD}

\begin{document}
\flushbottom
\maketitle
\thispagestyle{fancy}

\section{Introduction and Related Work}
\addcontentsline{toc}{section}{Introduction and Related Work}

Caregiver involvement is positively associated with middle school achievement, although the form of involvement matters \parencite{hill2009parental}. Caregivers' decisions to become involved are shaped by role beliefs, efficacy, and perceived opportunities to engage \parencite{hoover1997parents}. Yet many caregivers find it difficult to help with homework, particularly in mathematics, where curricula and problem-solving practices have grown increasingly complex and unfamiliar \parencite{pelemo2022parental,nguyen2024designing}. Artificial intelligence is now widely embedded in educational contexts, including homework support \parencite{feng2014implement,venugopalan2025combining}. Intelligent tutoring systems improve student learning in classrooms \parencite{vanlehn2011relative}, but their role in supporting caregivers is underexplored, leaving this design space underdeveloped.

Prior work identifies two approaches to caregiver integration. Instructional aids support caregivers during tutoring interactions, while motivational aids help families coordinate goals and effort over time. Both align with homework models in which caregivers' perceived responsibility and efficacy shape participation \parencite{hoover1997parents}, and they correspond to co-regulation during active support and shared regulation of effort and organization, respectively \parencite{hadwin2017self}. Empirical studies reflect this divide, emphasizing either live, AI-supported instructional participation by caregivers \parencite{nguyen2024designing} or asynchronous prompts that encourage positive parent-student exchanges around mathematics \parencite{santana2019having}. Yet prior work has typically examined caregiver \parencite{nguyen2024designing} and student \parencite{peng2024designing} perspectives separately, leaving unresolved how a single system might jointly accommodate their roles and preferences.

This problem also belongs in learning analytics. Learning analytics systems transform traces of learner activity into representations intended to support decisions about learning. Dashboard research has therefore examined which information stakeholders can interpret and use \parencite{schwendimann2017dashboard}. Reviews of student-facing systems call for closer attention to how reporting tools are designed and interpreted \parencite{bodily2017review}, while teacher-facing research shows that analytics become useful when a stakeholder can connect information to an instructional action \parencite{holstein2017intelligent,vanleeuwen2021teacher}. Homework adds a stakeholder who is rarely the target of this literature. One exception is ASSISTments, where teacher messages increased parents' perceived involvement in their children's education and the frequency with which they accessed student performance reports \parencite{broderick2011engagement}. However, what if caregivers share analytics with students? Caregivers may have distinct responsibilities, content knowledge, and authority. We use family-facing learning analytics to refer to representations and recommendations that translate learner traces for use by students and adult family support figures during home learning. We build on this work by examining how students and caregivers want to use such information when setting goals together or discussing a specific mathematics problem.

Studying caregivers and students together is essential because homework technologies must earn family buy-in. Research on family-school partnerships suggests that stronger outcomes are more likely when initiatives are intentionally designed to build the capacity of all stakeholders. These capacities include the skills, knowledge, confidence, and relationships that educators and families need to work together effectively in support of student learning \parencite{mapp2013partners}. At the same time, the quality of parental involvement matters. Uninvited monitoring or homework assistance has been linked to lower motivation and declines in achievement, with intrusive support potentially signaling low confidence in the student's competence \parencite{park2023parental}. Joint design also allows for the validation of ideas co-designed with only one stakeholder group.

In this paper, caregiver refers to a parent or other adult family support figure who assists with homework outside a professional teaching role. We do not treat caregivers as teachers or in-home tutors. The design problem is how analytics may help a non-expert adult understand student progress, coordinate goals, or provide bounded support when a student asks for help. This distinction matters because designs that require independent diagnosis of mathematics difficulty would place a different burden on families than designs that translate tutoring traces into plain-language guidance.

We designed and evaluated two AI-supported prototypes. The first is a shared goal-setting system designed to use real-time learning assessment data to support motivation, progress tracking, and intelligent goal recommendations. The second is a collaborative instructional system that provides caregivers with AI-generated guidance for supporting homework conversations in real time. The Shared Goal-Setting prototype transforms tutoring data into progress displays, goal recommendations, and notification settings. The Instructional Conversation Support prototype translates current problem-solving traces into caregiver-facing guidance. Together, they let us examine how the same family relationship changes when analytics support asynchronous monitoring versus in-the-moment assistance.

We conducted two design workshops and six remote interviews in which students and caregivers evaluated theory-driven design directions and prototypes derived from prior work. Participants suggested improvements through discussion, sketches, and annotations.
These activities were organized around three research questions. 
RQ1: What information from students' tutoring activity do students and caregivers find useful for shared goal setting and progress monitoring? RQ2: How do students and caregivers want tutoring activity data translated into caregiver guidance during problem solving? RQ3: What tensions arise when access and notification settings distribute control over these analytics between students and caregivers?

Our contribution is to show that family-facing learning analytics require attention to how interpretation and action are distributed across students and caregivers. The same learner trace does not carry the same meaning or support the same decision for both groups. Caregivers need enough context to interpret progress and determine what kind of support is appropriate, while students need analytics that support self-regulation and leave room to negotiate when and how others become involved. This extends learning analytics from representing learner activity to designing who interprets analytic signals, what decisions those signals support, and how decision-making authority is distributed across the people involved in learning.

\section{Method}
\label{sec:methods}

\subsection{Study Context and Participants}

We conducted two 2-hour design workshop sessions and six 60-minute remote interviews with caregiver-student pairs. We created two interactive prototypes based on theory and prior research: a Figma-based Shared Goal-Setting mockup and a functional Instructional Conversation Support prototype integrated with Lynnette, a linear-equation intelligent tutoring system developed using the Cognitive Tutor Authoring Tools \parencite{aleven2025ctat}. The workshops' goal was to validate these design directions with students and caregivers and to refine the prototypes through critique, sketches, and annotations. The tutoring system provided step-level correctness feedback, hints, and open-learner-model mastery bars based on Bayesian Knowledge Tracing \parencite{corbett1995knowledge}; the equation-solving skill model followed prior work with the same tutoring domain \parencite{long2018exactly}. Students solved equations by entering intermediate transformations and could request hints at each step. 

Participants were recruited via a U.S. university-affiliated outreach center, social media, and email lists. Study procedures were reviewed and approved by the institutional review board at Carnegie Mellon University. Four caregivers and ten students participated in the workshops. Six additional caregiver-student pairs completed the remote interviews, yielding 10 caregivers and 16 students overall. The first workshop included three caregiver-student pairs and three additional students. The second included one pair and three additional students. Students who attended without a caregiver role-played paired activities with a researcher when needed. Participants identified as 46\% Asian, 50\% White, and 4\% mixed race. Caregivers were predominantly female (80\%, $M$ = 47.9, $SD$ = 6.29), while students were 56\% female ($M$ = 13, $SD$ = 1.6, $n$ = 13 with known age). All participants provided consent or assent. Workshop participants each received a \$70 Amazon gift card. Remote interview participants each received a \$25 Amazon gift card. 

\subsection{Shared Goal-Setting Prototype}
\label{sec:goal-setting}

The Shared Goal-Setting prototype integrates the tutoring system's skill model and learning analytics into homework support. The mockup displayed progress metrics such as problems completed, unassisted accuracy, and estimated skill mastery. Envisioned as an asynchronous tool for shared regulation, it allows caregivers and students to monitor homework progress and receive notifications. It extends student-centered, data-driven goal-setting work \parencite{peng2024designing} and was presented as an interactive Figma mockup using simulated log data to explore goal setting and accountability.

\begin{figure}[ht]
\centering
\includegraphics[width=\linewidth]{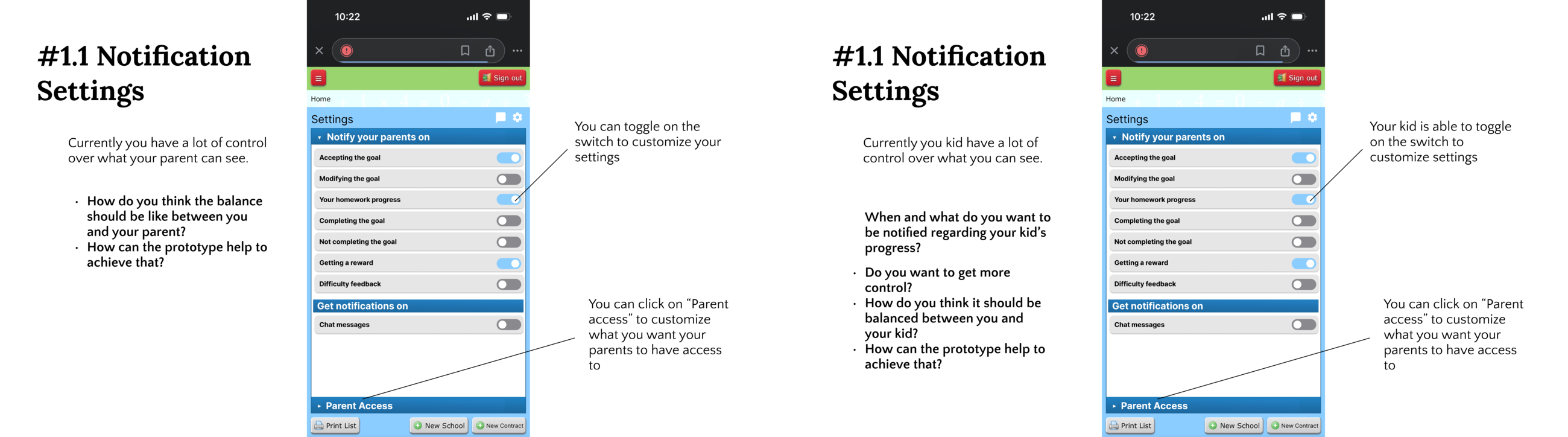}
\caption{Notification settings in the Shared Goal-Setting mockup. Students and caregivers saw the controls shown here as well as separate progress displays and goal recommendations.}
\label{fig:goal}
\end{figure}

The mockup used simulated tutoring data to display line and ring graphs of progress toward goals, including practice efficiency and estimated mastery. Caregivers and students could customize when caregivers were notified about progress or missed goals (Figure~\ref{fig:goal}). The mockup included feedback on whether a goal appeared appropriately challenging. Prior work on caregiver reminders suggests that brief prompts can foster positive parent-student exchanges \parencite{santana2019having}. In the present study, the displays and notification controls served as concrete analytics objects through which participants could discuss what should be visible, interpretable, and controllable by each family member.

\subsection{Instructional Conversation Support Prototype}
\label{sec:instructional-prototype}

The synchronous Instructional Conversation Support prototype extends prior design work with caregivers \parencite{nguyen2024designing} and a system that combined tutoring-system intelligence with large language model-generated message recommendations for caregivers \parencite{venugopalan2025combining}. Participants in the present study were distinct from those in \textcite{nguyen2024designing}. Caregiver responses to Instructional Conversation Support also informed \textcite{venugopalan2025combining}, which focused on message quality and caregiver experiences. Here, we examine student and caregiver perspectives across both prototypes. Drawing on live student interactions such as hint use, accuracy, and viable next steps, the system offers tailored prompts to help caregivers support their child during math homework. Messages update with each interaction, at most once every 30 seconds, and were developed using prompt engineering grounded in the CLEAR framework \parencite{LO2023102720}. The design draws from effective tutoring practices \parencite{thomas2023tutor} and extends prior Wizard-of-Oz work by adding real-time insight into student accuracy and next steps. Students also received a notification button to request caregiver support.

\begin{figure}[ht]
\centering
\includegraphics[width=0.94\linewidth]{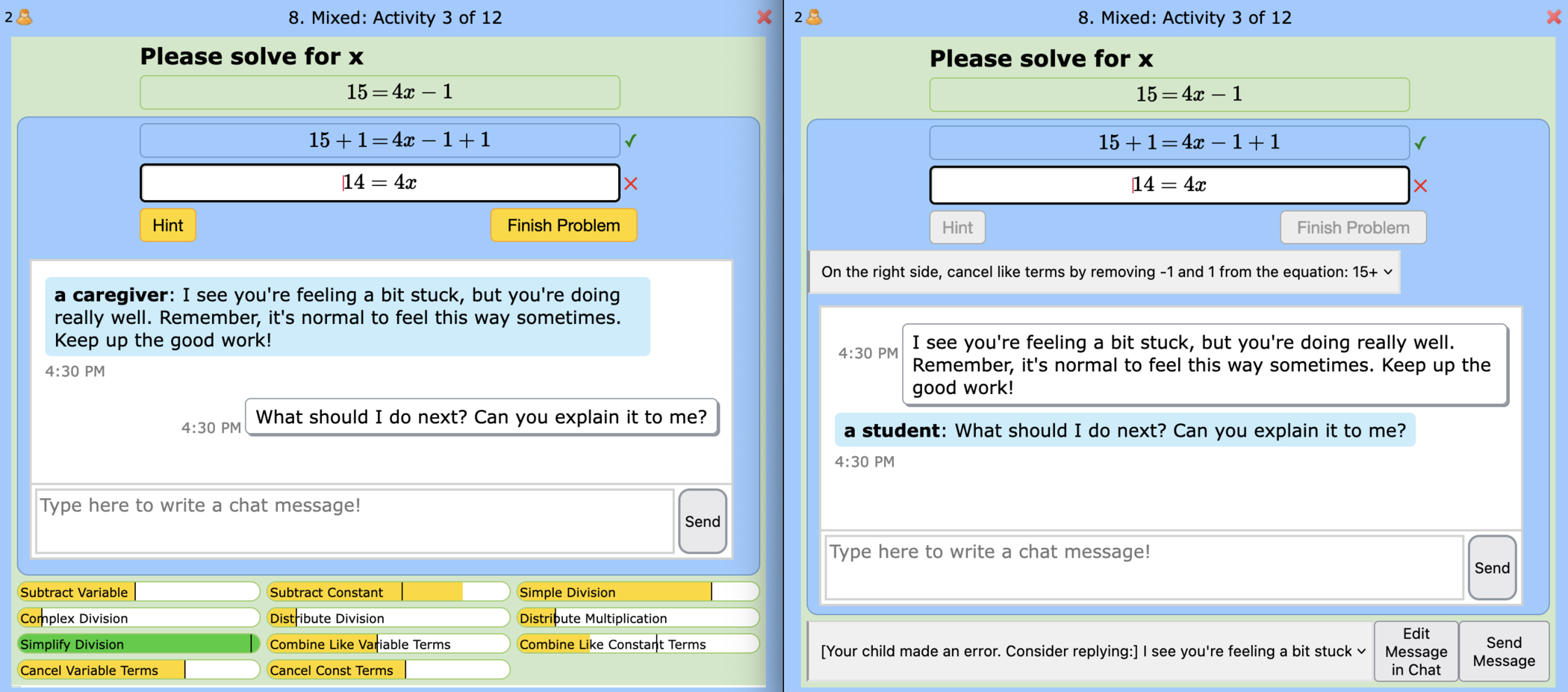}
\caption{Instructional Conversation Support prototype. The student view shows the tutoring interaction and caregiver chat. The caregiver view combines recent problem-solving information with a generated message recommendation.}
\label{fig:conversation}
\end{figure}

The problem-solving view (Figure~\ref{fig:conversation}) allows caregivers to follow a student's process, including correct and incorrect steps, hint use, and skill progress. Adaptive message recommendations use model-tracing information to suggest prompts such as asking for self-explanation. Problem-solving previews show up to three viable next steps with short explanations. The prototype made students' problem-solving processes visible to caregivers and suggested how they might help.

\subsection{Procedure}

The prototype evaluation activities began with a joint goal-setting activity using pen and paper. A structured homework-contract prompt asked students and caregivers to negotiate practice goals and possible rewards. Next, participants explored the Shared Goal-Setting prototype on separate devices. A facilitator conducted brief interviews during exploration. Semi-structured interviews and screenshot annotations followed. The second workshop also included idea cards derived from the first workshop to prompt discussion. In the second stage, students practiced independently with the Instructional Conversation Support prototype. At the same time, caregivers explored the student interface, progress indicators, and skill visualizations. Students had access to hints and the caregiver notification feature. After a help request, caregivers joined the interaction and assessed the usefulness, tone, and timing of system-recommended messages. Students evaluated when and how caregiver support was helpful. Students without a participating caregiver role-played with researchers. The six remote interviews focused on this second prototype. Student-caregiver pairs joined separate Zoom rooms and followed the same staged interaction. They described desired changes verbally instead of completing screenshot annotations. The two prototypes differed in fidelity. Shared Goal-Setting used simulated data in an interactive mockup, while Instructional Conversation Support was functional inside the tutoring system. Responses to both prototypes informed the design recommendations.

\subsection{Qualitative Analysis}

All audio recordings were transcribed using OpenAI Whisper or Zoom. Transcripts of two participants speaking Mandarin Chinese due to limited English proficiency were verified by a bilingual team member. We conducted thematic analysis on data from workshops, interviews, and annotations using open coding. Two researchers independently developed initial codes, then iteratively grouped and compared subcodes to develop themes aligned with the research questions \parencite{saldana2021coding}. A final discussion consolidated themes to reduce individual coder bias. Annotations were curated for design-relevant insights on progress tracking, caregiver notifications, messages, and student-caregiver interactions.

The analysis proceeded in three passes. First, each researcher coded transcripts independently and recorded candidate interpretations close to participant language. Second, the researchers compared codes, discussed disagreements, and merged overlapping concepts into shared theme definitions. Third, they checked those themes against screenshot annotations and workshop artifacts to determine whether the same design concern appeared across data sources. The purpose of coding was to develop interpretive themes. 
We report participant counts only when the source material supported a clear denominator. We interpreted responses from joint activities with attention to how the other family member's presence might shape expressions.

\section{Findings}

\subsection{RQ1: Progress Information, Interpretation, and Goal Flexibility}

During the goal-setting workshop activities, both caregivers and students expressed interest in reports on skill mastery and progress toward goals. Both groups preferred calibration of progress to class-level learning references. Students preferred goal-setting support that highlights progress toward mastery, valuing clear, curriculum-aligned reminders of their learning growth. Caregivers also preferred benchmarks that allow them to contextualize students' performance levels in relation to class norms or curricular standards. C4 asked for a reference that could indicate whether a student had an ``8th grade level understanding of this skill.'' The request shows a problem with raw mastery estimates. A percentage or mastery bar was less useful to caregivers when they could not connect it to an understandable curricular target.

Caregivers also preferred information that includes specific mistakes and conceptual misunderstandings to better assess their student's performance. C2 proposed ``a section showing which questions they got wrong and where they need help from the software.'' This preference tied analytics to a specific caregiver decision. Participants wanted evidence that indicated whether help was needed and what the help should address, without requiring caregivers to diagnose the mathematics independently.

Caregivers discussed short-term rewards and progressive challenges as ways to support goal completion. C3 proposed increasing rewards as more goals were achieved, while C1 suggested adding challenge questions for students seeking higher-level tasks. Students placed more emphasis on flexibility. S1 explained, ``If you're getting progressively better, you can update the amount of time or the skills or the goal to keep you progressing.'' The same progress data therefore supported different expected actions. Caregivers often read the displays as information for monitoring and accountability. Students often read them as information for revising their own goals.

\subsection{RQ2: Instructional Guidance and Message Authenticity}

In discussions of Instructional Conversation Support, six caregivers preferred direct, content-focused recommendations, two found both content and motivational support useful, and one preferred to provide motivational help independently of the system. Three caregivers highlighted how content-level recommendations could help when they were unsure of the correct next step or feared giving incorrect guidance. C10 said, ``I think it's nice to have these options because sometimes you get frustrated when you don't know the right things to say...you might say the wrong thing.'' C8 wanted recommendations ``based on the mistakes or the steps'' where the student had difficulty. These responses favored analytics that interpreted current problem-solving traces instead of asking the caregiver to infer the problem from an overall score.

Caregivers who favored content-level support often took a results-oriented approach. C6 described motivational support as ``just filler.'' C10 noted that their children ``wouldn't probably react well to praising the effort.'' Students echoed this view. S6 said, ``I feel like I don't need a lot of motivational help. I think it's more like solving the equation,'' while S5 described praise for a correct answer as unnecessary. Some students still appreciated brief encouragement. S10 suggested something simple like ``good job.'' Relatedly, caregivers generally used AI-recommended messages with little customization, though three preferred writing messages themselves. C6 was skeptical of motivational prompts, describing system-authored wording as inauthentic. Students were more critical of message authorship. Nine of the 16 students questioned whether messages were AI-generated. S10 said one message ``sound[s] like a computer,'' and S16 described generated wording as ``very different from what a parent would say.'' Three of seven caregivers who commented on tone also described messages as scripted or inauthentic. Participants valued help with interpreting students' work but questioned the authenticity of AI-generated messages.

Students and caregivers also valued prompts that encouraged metacognition. C9 favored questions such as ``Walk me through it'' because they asked students to explain their reasoning. C8 similarly wanted students to speak their thought process aloud. S15 said that asking ``can you tell me what you did first'' was helpful because ``it makes people rethink it.'' S13 preferred explaining why a step was taken instead of having a caregiver simply state the next operation. Students also preferred using system-generated hints before seeking caregiver help. S16 described requesting a caregiver only after using a hint and still being unable to find the correct answer. This ordering positioned caregiver assistance as an additional resource after the learner had used available tutoring support.

\subsection{RQ3: Control Over Monitoring and Help Activation}

In discussions about goal setting and monitoring, caregivers expressed differing preferences for oversight. Some prioritized strict rules and close oversight. Others supported student choice over goal difficulty and greater independence. C2 suggested that students ``could probably choose what they want'' based on difficulty level. Students in these discussions valued flexibility while still acknowledging that caregivers might see overall progress.

Caregivers and students disagreed about who should decide when notifications were sent. C7 preferred automatic notifications, asking, ``how else are we going to make progress here. We're just going to leave it in the hands of a minor.'' Students more consistently wanted control over when caregiver involvement was activated. S8 described close monitoring as ``helicoptery'' and valued a design where children ``can pick and choose when they need their parents.'' The tension was therefore more specific than a general preference for privacy or visibility. It concerned who controls the transition from a learning trace to interpersonal intervention.
Table~\ref{tab:implications} summarizes the role-specific design implications across the two prototypes. The same analytic function took on different meanings depending on what each family member was expected to do with the information.

\begin{table}[ht]
\caption{Role-specific actionability in the two prototypes}
\centering
\small
\begin{tabular}{p{0.19\linewidth}p{0.31\linewidth}p{0.39\linewidth}}
\toprule
Analytics function & Observed stakeholder need & Design implication \\
\midrule
Progress and mastery & Caregivers wanted interpretable evidence of difficulty. Students wanted flexible goals. & Connect progress indicators to a clear learning target and preserve student goal adjustment. \\
Problem-solving traces & Caregivers wanted help interpreting errors and next steps. & Translate traces into plain-language guidance tied to the current problem. \\
Notifications & Caregivers varied in desired oversight. Students wanted control over help activation. & Make notification authority configurable and visible to both roles. \\
Generated messages & Students often rejected AI-authored motivational language. & Prioritize instructional prompts based on the student's current work and make system authorship clear. \\
\bottomrule
\end{tabular}
\label{tab:implications}
\end{table}

\section{Discussion}

\subsection{Family-Facing Analytics Require Role-Specific Actionability}

Prior dashboard research emphasizes the importance of presenting information that stakeholders find interpretable and useful \parencite{schwendimann2017dashboard,bodily2017review}. Our findings suggest that these needs differ within families. A mastery estimate may help students track their learning but leave caregivers unsure how to help. Similarly, automatic notifications may help caregivers monitor progress while limiting students' control over when they receive help. Family-facing analytics should therefore account for both stakeholders' information needs and preferences for caregiver involvement.

Both groups wanted progress anchored to understandable learning references. Caregivers also struggled to interpret skill meters, particularly what partial mastery signifies. Representing mastery as concrete remaining steps toward completion may improve interpretability and support more informed goal adjustment. Students valued flexibility to adjust goals based on progress and performance, which aligns with self-regulation during homework \parencite{hadwin2013calibration}. For learning analytics, the design implication is to separate visibility from intervention. A caregiver may need a legible account of progress without receiving automatic control over every goal change, while a student may need access to the same data for self-regulation without losing the ability to decide when help is requested. Sharing minors' learning data with caregivers raises questions about privacy and consent. Students should know which information caregivers receive and what events trigger notifications.

Students and caregivers consistently favored content-level guidance grounded in the student's ongoing problem solving. Caregivers, especially those uncertain about middle school mathematics, valued recommendations that translated system traces such as errors or hint use into concrete suggestions for what to discuss next. This aligns with prior caregiver-focused design research showing that problem-specific context matters for caregiver participation in tutoring systems \parencite{nguyen2024designing,pelemo2022parental}. Participants also identified limits of chat-based interaction for instructional coordination, emphasizing the value of shared visual spaces that allow caregivers and students to externalize reasoning together.

Motivational message recommendations exposed a different issue. Caregivers often trusted system-generated prompts, while students frequently experienced them as scripted or inauthentic when framed as their caregiver's voice. Making AI involvement explicit and allowing caregivers to adapt suggested language may better preserve the relational authorship of caregiver-student communication. This distinction matters for analytics systems that move from reporting to generation. Translating a trace into an explanation of difficulty is different from translating that trace into social language attributed to another person. Family-facing systems should make the source of generated communication visible.

\subsection{Caregiver Capacity, Equity, and a Research Agenda for Family-Facing Analytics}

Family-facing learning analytics raises a different stakeholder problem from the student- and teacher-facing settings that dominate dashboard research. Prior work has emphasized whether analytics are interpretable and actionable for their intended users \parencite{schwendimann2017dashboard,bodily2017review,vanleeuwen2021teacher}. Our findings suggest that family-facing systems must also account for differences in role and authority. The most useful caregiver-facing information in our study translated learner traces into a bounded decision about whether support was needed and what form that support might take. This suggests that actionability in family-facing learning analytics depends on matching an analytic representation to the decision a particular family member is expected to make.

More caregiver visibility should not be treated as an outcome in itself. Future studies should test whether particular representations improve support decisions, for example by comparing mastery scores with plain-language explanations of recent difficulty or general notifications with problem-specific guidance. Relevant outcomes include whether caregivers identify when help is warranted, what support they provide, and whether students subsequently persist, seek help, revise goals, or learn. This moves family-facing analytics from preference evidence toward tests of how representations shape learning-related decisions.

Homework involves self-regulation, co-regulation, and shared regulation \parencite{hadwin2017self,hadwin2013calibration}. Our findings locate these processes in three observable coordination decisions: progress monitoring, goal revision, and help-seeking. Longitudinal learning analytics studies can test how sharing settings, goals, help requests, and caregiver responses relate to subsequent student activity and learning, including how caregiver guidance affects students' independent problem solving.
Equity is central to this research agenda. Caregiver-facing systems require time, attention, device access, and language access, while caregivers may already face difficulty supporting unfamiliar mathematics \parencite{pelemo2022parental,nguyen2024designing}. Analytics may reduce this burden by interpreting errors, hint use, or next steps, but frequent monitoring or synchronous participation creates new demands. Evaluations should therefore measure caregiver burden and participation alongside student outcomes and compare lower-burden summaries or configurable notifications with synchronous guidance.

The present study provides initial design evidence for these questions. The sample included 10 caregivers and 16 students who volunteered to participate. Most caregivers were women, and participants identified primarily as White or Asian. We did not collect household income, caregiver education, work schedules, or other measures needed to examine variation in family resources. Some activities were conducted jointly, which may have affected what students expressed in front of caregivers. The two prototypes also differed in fidelity, and the structured linear-equation tutor provided live traces such as errors, hints, mastery estimates, and viable next steps. Future work should therefore recruit families with greater variation in socioeconomic background, language, caregiver availability, and educational experience, and should test family-facing analytics in less structured domains such as writing and reading. These studies would establish which design principles generalize.

\section{Conclusion}

As AI increasingly supports homework, caregivers may take on new roles in relation to tutoring systems, yet these roles remain poorly understood in the design of analytics tools. This study examined how middle school students and caregivers jointly responded to two AI-supported homework prototypes: one for shared goal-setting and progress monitoring, and one for real-time instructional conversation support. Caregiver involvement was most valued when supported by interpretable, content-specific information that helped caregivers understand student progress and contribute during homework. Students valued autonomy over when and how caregiver support was activated, and they often experienced AI-generated motivational messages as inauthentic.

Our results identify a specific requirement for family-facing learning analytics. Systems should separate visibility from intervention. Caregivers need interpretable signals for deciding when and how to help, while students need control over goals, help-seeking, and whether learning data trigger family involvement. The theoretical contribution is to treat actionability as role-specific. The value of an analytic signal depends on who interprets it, what decision it supports, and who holds authority to act. The practical contribution is a set of design directions for progress displays, notifications, guidance based on students' current work, and generated communication. For learning analytics, family coordination therefore becomes a design concern alongside prediction and visualization. Future work should test these relationships in longer deployments and across families with different resources, routines, and availability.

\section*{Acknowledgements}
\addcontentsline{toc}{section}{Acknowledgements}
This research was funded by the Institute of Education Sciences (IES) of the U.S. Department of Education (Award \#R305A220386). 
Yan was supported by the National Science Foundation Research Experiences for Undergraduates program.

\phantomsection
\printbibliography

\end{document}